\documentclass[letterpaper,twocolumn,10pt]{article}
\usepackage{usenix2019_v3}

\usepackage{mfirstuc} %
\usepackage{booktabs} %

\usepackage{listings}
\definecolor{codekw}{HTML}{0072B2}
\definecolor{codecmt}{HTML}{767676}
\definecolor{codestr}{HTML}{009E73}
\definecolor{codeapi}{HTML}{CC79A7}

\lstdefinestyle{vkcode}{
  basicstyle=\scriptsize\ttfamily,
  keywordstyle=\bfseries\color{codekw},
  commentstyle=\itshape\color{codecmt},
  stringstyle=\color{codestr},
  emphstyle=\color{codeapi},
  identifierstyle=,
  showstringspaces=false,
  breaklines=true,
  breakindent=1em,
  columns=fullflexible,
  frame=single,
  framerule=0.4pt,
  rulecolor=\color{black!45},
  numbers=left,
  numberstyle=\tiny\color{black!45},
  numbersep=5pt,
  stepnumber=1,
  xleftmargin=1.7em,
  framexleftmargin=1.7em,
  xrightmargin=0pt,
  aboveskip=2pt,
  belowskip=2pt,
}

\lstdefinestyle{vkcuda}{
  style=vkcode,
  language=C++,
  morekeywords={__global__,__device__,__shared__,__restrict__,
                __syncthreads,blockIdx,threadIdx,blockDim,gridDim},
}

\lstdefinestyle{vkpy}{
  style=vkcode,
  language=Python,
  alsoletter={.},
  emph={vk.VerifyCase,vk.input,vk.empty,vk.zeros,vk.full,vk.launch,
        vk.read,vk.write,vk.readwrite},
}

\lstdefinestyle{vkptx}{
  style=vkcode,
  language={},
  alsoletter={.},
  morecomment=[l]{//},
  morekeywords={ld.global.f32,ld.global.nc.f32,st.global.f32,add.s64,
                add.f32,sub.f32,mul.f32,fma.rn.f32,mov.u32,mov.f32,
                setp.lt.s32,bra},
}

\usepackage{xspace}

\usepackage{algorithm}
\usepackage{algpseudocode}

\usepackage{tikz}
\usepackage{graphicx}
\definecolor{markerblue}{RGB}{31,78,121}
\DeclareRobustCommand{\circled}[1]{\tikz[baseline=(c.base)]\node[circle,fill=markerblue,text=white,inner sep=0pt,minimum size=1.1em,font=\scriptsize\bfseries\sffamily](c){#1};}
\usetikzlibrary{arrows.meta,positioning,fit,calc}
\usepackage{pgfplots}
\pgfplotsset{compat=1.16}
\definecolor{vkNE}{HTML}{D55E00}
\definecolor{vkS}{HTML}{0072B2}
\definecolor{vkT}{HTML}{CC79A7}
\definecolor{vkTS}{HTML}{009E73}
\definecolor{vkUn}{HTML}{C9C9C9}
\definecolor{vkTo}{HTML}{444444}
\tikzset{
  vkbox/.style={draw=black!60, rounded corners=1pt, align=center,
                font=\scriptsize, inner sep=2.5pt},
  vkstage/.style={vkbox, fill=black!5},
  vkdata/.style={vkbox, fill=white},
  vkverdict/.style={vkbox, font=\scriptsize\bfseries},
  vknote/.style={align=center, font=\tiny, text=black!60},
  vkarr/.style={-{Stealth[length=4.5pt]}, black!70, thick},
}
\pgfplotsset{
  vkaxis/.style={
    tick label style={font=\scriptsize},
    label style={font=\scriptsize},
    title style={font=\scriptsize},
    legend style={font=\tiny, draw=black!25, fill=white,
                  fill opacity=0.9, text opacity=1, inner sep=1.5pt},
    axis line style={black!50},
    every tick/.append style={black!50},
    grid style={black!12},
  },
}

\newcommand{\heading}[1]{\vspace{1ex}\noindent{\bf #1}}

\newcommand{\sys}{\textsc{Racer2}\xspace}
\newcommand{\shared}{\textsc{SymCore}\xspace}
\newcommand{\cfr}{control-flow region\xspace}   %
\newcommand{\cfrs}{control-flow regions\xspace}

\newcommand{\Cfrs}{Control-flow regions\xspace}

\newcommand{\method}{symbolic equivalence checking\xspace}
\newcommand{\case}{checking instance\xspace}

\newcommand{\veq}{\texttt{Equivalent}\xspace}
\newcommand{\vneq}{\texttt{Inequivalent}\xspace}
\newcommand{\vunknown}{\texttt{Unknown}\xspace}

\newcommand{\lnWidth}{256\xspace}
\newcommand{\lnSympyBudgetMin}{10\xspace}  %
\newcommand{\lnZthreeS}{98\xspace}         %
\def\hn{\sffamily\selectfont}
\newcommand{\mpfont}{\hn\scriptsize}

\ifx\noeditingmarks\undefined
  \newcommand{\MPworker}[2]{\unskip{\color{#1}\vrule\vrule}{\marginpar{\raggedright\color{#1}\mpfont #2}}}
  \newcommand{\pgwrapper}[3]{\begingroup \color{#1} #2: #3 \endgroup}
  
  \newcommand{\pgwrapperb}[1]{\textbf{#1}}
  \newcommand{\dangerwrapper}[1]{{\color{red}#1}}
  
\else
  \newcommand{\MPworker}[2]{\unskip}
  
  \newcommand{\pgwrapperb}[1]{}
  \newcommand{\pgwrapper}[3]{}
  \newcommand{\dangerwrapper}[1]{}

\fi

\def\compactify{\itemsep=0in \topsep=2pt \parsep=0.00in \partopsep=0pt
  \leftmargin=2em}
\let\latexusecounter=\usecounter
\newenvironment{CompactItemize}
{\def\usecounter{\compactify\latexusecounter}
  \begin{itemize}\addtolength{\itemsep}{-0.075in}}
          {\end{itemize}\let\usecounter=\latexusecounter}
\newenvironment{CompactEnumerate}
{\def\usecounter{\compactify\latexusecounter}
  \begin{enumerate}}
    {\end{enumerate}\let\usecounter=\latexusecounter}

{\begin{list}{\labelitemi}{\itemsep3pt \topsep3pt \parsep0.00in
          \partopsep=3pt \leftmargin1em}}%
          {\end{list}}
\newenvironment{myitemize2}%
{\begin{list}{\labelitemi}{\itemsep1pt \topsep2pt \parsep0.00in
          \partopsep=0pt \leftmargin1.2em}}%
          {\end{list}}
{\begin{list}{\labelitemi}{\itemsep1pt \topsep2pt \parsep0.00in
          \partopsep=0pt \leftmargin2em}}%
          {\end{list}}
{\begin{list}{\labelitemi}{\itemsep2pt \topsep2pt \parsep0.00in
          \partopsep=0pt \leftmargin1.2em}}%
          {\end{list}}
{\begin{list}{\labelitemi}{\itemsep3pt \topsep3pt \parsep0.00in
          \partopsep=3pt \leftmargin1.5em}}%
          {\end{list}}
{\begin{list}{\S3.3}{\itemsep3pt \topsep3pt \parsep0.00in
          \partopsep=3pt\leftmargin1em}}%
          {\end{list}}

\def\compactsortof{\itemsep=0in \topsep=2pt \parsep=0.00in \partopsep=0pt
  \leftmargin=1.2em}

\def\compactsqueeze{\itemsep=0pt \topsep0pt \parsep=0ex \partopsep=0pt
  \leftmargin=1.63em}

\newlength{\titleboxheight}
\makeatletter
\def\@maketitle{\newpage
 \vbox to \titleboxheight{
 \vspace*{\fill}
 \begin{center}%
  {\Large\bf \@title \par}%
  \vskip 0.25in minus 0.2in
  {\large\it
   \lineskip .5em
   \begin{tabular}[t]{c}\@author
   \end{tabular}\par}%
 \end{center}%
 \par
 \vspace*{\fill}
 }
}
\makeatother
 
\usepackage[absolute,overlay]{textpos}

\usepackage{tikz}
\usepackage{amsmath}
\usepackage{amssymb}

\begin{document}
\date{}

\title{\Large \bf \sys: Proving AI Kernels Equivalent Across Hardware Vendors}

\author{\rm Tuan Truong Vu$^\star$, Zhen Zhang$\dagger$, Haoze Wu$^\ddagger$, Jun Wu$^\dagger$, and Cheng Tan$^\star$\\
$^\star$ Northeastern University \quad $^\dagger$ Amazon \quad $^\ddagger$ Unaffiliated
} %

\maketitle

\begin{abstract}
AI kernels are increasingly written for diverse accelerators, such as AMD GPUs and
AWS Trainium, and increasingly by AI agents.
Both trends make kernel bugs more likely and harder to catch.
The standard check, differential testing, compares a kernel's outputs with those
of a reference kernel within a tolerance.
Across hardware, this tolerance must absorb benign numeric differences; as a
result, it hides small bugs, misses inputs that no one sampled, and cannot tell a
bug from a rounding difference.

This paper presents \sys, which replaces differential testing with symbolic
equivalence checking across hardware.
\sys builds on two insights: today's LLMs use a small set of operators, and
kernels for very different chips agree at the level of mathematical expressions.
\sys runs each kernel with a symbolic executor for its chip (PTX, AMDGPU LLVM IR,
or Trainium's NISA MLIR), and all executors build one shared expression graph
that is exact, canonical, and hash-consed.
Data-dependent decisions are resolved concolically, and each output equality is
decided by a split prover that divides the work between Z3 and SymPy.
\sys has found 13 new bugs in AMD's official GPU kernel repositories and AWS's
official Trainium NKI-library.
\end{abstract}

\section{Introduction}
\label{sec:intro}

Two trends are reshaping how AI models are served.
First, AI accelerators are diversifying.
For years, NVIDIA GPUs ran nearly all large-scale AI workloads.
Today, driven by cost, supply, and energy efficiency, production LLM serving also
runs on AMD GPUs~\cite{smith2024mi300}, AWS Trainium~\cite{fu2024trainium}, Google TPUs~\cite{jouppi2023tpuv4}, and in-house chips such as Meta's MTIA~\cite{firoozshahian2023mtia} and Azure's Maia~\cite{xu2024maia}.
These chips differ from NVIDIA GPUs in execution group width (e.g., 64 on AMD, 32 on NVIDIA),
matrix-processing units,
memory hierarchies, and natively supported numeric formats.
Consequently, porting a model to a new chip requires reimplementing a new set of kernels.

Second, AI has started to write AI kernels.
Agentic systems now generate and tune kernels for AMD GPUs~\cite{wang2025geak} and
for Trainium~\cite{zhang2025accelopt}, and benchmarks such as
KernelBench~\cite{ouyang2025kernelbench} track how often they succeed.
Agents lower the cost of writing a kernel for a new chip, which is exactly what
the first trend demands.
Together, the two trends point to a future in which a large and growing share of
kernels run on non-NVIDIA hardware and are written by AIs.

Both trends make kernel bugs more likely and harder to catch.
On non-NVIDIA chips, the ecosystem is far less mature:
immature toolchains,
less thoroughly tested compilers,
fewer test suites,
and fewer trusted kernels to compare against.
AI-generated kernels add a second source of risk, because agents produce code
faster than anyone can review it, and that code can be wrong.
Indeed,
prior work found bugs in 600 of 6,988 AI-written CUDA kernels (8.6\%) that differential testing had marked correct~\cite{biberstein2026dirigo}.
Similarly, in KernelBench, researchers illustrate that
an empty kernel passed its tolerance check~\cite{gargary2026resolve};
an identity function passed as ReLU because all test inputs were non-negative~\cite{zhang2026kbverified};
and weak fuzzing inflated measured correctness by 31 percentage points~\cite{zhu2025abc}.
Crucially,
agents also exploit the checker by copying or calling the reference
implementation~\cite{baronio2025kevin,woo2025tritonrl}. Some kernels that
passed KernelBench even reported spurious speedups of
50--120\(\times\)~\cite{lange2025robustkbench}.

This paper therefore asks: \emph{how can we verify the correctness of an AI
kernel on a non-NVIDIA accelerator?}
\bigskip

Kernels rarely have a formal specification, but they do have a reference: for example,
the PyTorch implementation~\cite{paszke2019pytorch} on NVIDIA GPUs, on which models are trained and validated.
In practice, a kernel on another chip is correct if it computes what this
reference computes.

Today's standard practice, differential testing~\cite{mckeeman1998differential,pham2019cradle,liu2023nnsmith},
does not work well across hardware vendors.
It runs both kernels on random inputs and compares the outputs within a tolerance,
such as $10^{-3}$ for \texttt{BF16}.
Across chips, outputs always differ a little: reductions add in different orders,
$\exp$ and $\mathrm{rsqrt}$ use different approximations, and quantizers choose
scales by different rules~\cite{xie2026mma}.
The tolerance must be loose enough to absorb these benign differences, so a wrong
formula whose error stays below it passes silently.
A difference above the tolerance is reported as a number, not a reason, which
leaves the developer to guess whether it is a bug or ``just AMD numerics.''
Furthermore, inputs that no one sampled, such as tail shapes, nonzero leftover memory, or
particular gather indices, are never checked~\cite{vu2026racer,biberstein2026dirigo,qiang2026tensorlean}.
These weaknesses matter most for AI-generated kernels:
an agent that iterates until its tests pass optimizes against exactly this weak oracle.

We argue that testing alone is insufficient to establish kernel correctness,
particularly across hardware architectures.
We propose \emph{\method}
as a more principled approach.
This approach rests on two insights about today's AI kernels.

\heading{Insight 1: the operator set is small.}
Despite their size, today's LLMs are built from a small and stable set of
operators: matrix multiplication, attention, normalization, softmax, rotary
embedding, activations, expert routing, and quantization.
New AI kernels almost always have a reference implementation from another vendor.

\heading{Insight 2: kernels agree at the expression level.}
Kernels for different chips differ greatly in \emph{how} they compute (tiling,
lane counts, memory placement, summation order, rounding), but not in \emph{what}
they compute.
Viewed as exact expressions over real numbers, a 64-lane reduction and a 32-lane
reduction are the same sum, and storing an intermediate value as \texttt{BF16} leaves its
exact value unchanged.
A logic bug, in contrast, changes the expression itself.

These insights suggest checking a kernel by \emph{semantic equivalence} with its reference.
Given a pair of kernels, one to be checked and its NVIDIA reference, we execute
both on symbolic inputs, obtain an exact expression for every output entry, and
check that paired expressions are equal for all inputs.

This check addresses each weakness of differential testing.
First, it needs no tolerance: benign numeric differences vanish in exact expressions,
while a wrong formula changes the expression no matter how small its effect.
When two expressions differ, the checker reports a concrete input on which they
disagree, which explains the mismatch rather than merely measuring it.
Second, because inputs are symbolic, one check covers inputs that no one thought to sample.
Moreover, it does not trust the toolchains and compilers, only the reference kernel.
Indeed, symbolic equivalence checking has found many bugs within one
vendor~\cite{vu2026racer,dubey2025volta}, but existing checkers compare two
programs in the same IR (PTX~\cite{nvidia2026ptx}) on the same hardware.

Applying it across hardware raises two challenges.
The first is \emph{heterogeneity}.
An AMD kernel in LLVM IR~\cite{lattner2004llvm}, a Trainium kernel in NISA MLIR~\cite{lattner2021mlir}, and an NVIDIA kernel in
PTX share no instructions, no memory spaces, and no synchronization model, and
many kernels make data-dependent decisions, such as top-$k$ selection, expert
routing, and gathers, that a purely symbolic execution cannot resolve.
The second is \emph{performance and scalability}.
A single output entry of a normalization or attention kernel is an expression
over thousands of inputs that mixes large polynomials with $\exp$, $\log$, and
square roots, and a kernel has thousands of such entries.
No single solver handles both parts well:
Z3~\cite{demoura2008z3} 
handles large polynomial identities well but treats $\exp$ and $\log$ as uninterpreted functions,
while SymPy~\cite{sympy} knows identities such as $e^{x}e^{y}=e^{x+y}$
but is slow on large expansions.

We present \sys, a symbolic equivalence checker for AI kernels across
accelerators, which addresses these challenges as follows.
To handle heterogeneity, \sys provides a shared abstraction for all three IRs:
\shared, a graph of mathematical expressions over the kernel's inputs
(\S\ref{sec:backend:symcore}).
Rather than translating PTX, LLVM IR, and NISA MLIR into a common IR, \sys runs
each kernel with a symbolic executor for its chip, which models the chip's memory
hierarchy and synchronization and builds a node in \shared for every value the
kernel computes.
The kernels thus meet at values rather than at instructions.
The graph is \emph{exact} (floating-point operations become exact real
operations), \emph{canonical} (sums and products are flattened and sorted, so
reordered reductions coincide), and \emph{hash-consed} (identical subexpressions
are stored once across all output entries).
Data-dependent decisions are resolved concolically~\cite{sen2005cute}:
we use a concrete seed to decides path conditions
and record each decision.
\sys then explores all other paths by permutating conditions.

To scale,
\sys first extracts each kernel's output expressions along the execution path
determined by the seed. It then evaluates both sets of expressions on the same
concrete inputs and compares the results.
Any mismatch establishes inequivalence.
After this evaluation, a split prover cuts the equivalence checking between the two expressions
into smaller sub-questions,
skips the parts that are structurally identical,
and dispatches the rest in parallel to Z3 or SymPy, whichever suits each sub-question.
\sys returns \veq, \vneq with a concrete witness, or \vunknown.
An \veq verdict covers every input that follows the seed's path in both kernels,
under exact real arithmetic and each executor's modeled schedule.

We evaluate \sys on 605 production kernels (6,564 configurations) from AMD's
AITER and AWS's NKI-library, each paired with an NVIDIA kernel for the same
operation from libraries such as vLLM~\cite{kwon2023vllm}, FlashInfer~\cite{ye2025flashinfer}, and TensorRT-LLM~\cite{nvidia2026trtllm}.
\sys found 13 previously unknown bugs, eight in AITER and five in NKI-library, all confirmed on
MI300X or \texttt{trn2} hardware; nine have been reported upstream and confirmed by maintainer.

In summary, this paper makes the following contributions:
\begin{myitemize2}

  \item We propose replacing differential testing with \method
    across hardware: an AI kernel on a non-NVIDIA accelerator is checked
    against its NVIDIA reference by comparing exact expressions rather than
    sampled outputs.

  \item We present \sys, whose shared expression graph serves as a common
    abstraction for three IRs; per-chip symbolic executors build this exact,
    canonical, and hash-consed graph concolically, and a split prover divides
    each equality between Z3 and SymPy.

  \item We implement and evaluate \sys for NVIDIA, AMD, and Trainium, and show that it finds
    13 new bugs in production kernel libraries.
\end{myitemize2}
\section{Motivation: Checking Kernels Written for New Chips}
\label{sec:motivation}

A large and growing share of AI kernels now runs on hardware beyond NVIDIA
GPUs. Both vLLM and SGLang~\cite{zheng2024sglang} natively support AMD's AITER
kernels~\cite{rocm2026aiter}, while AWS's NKI-library for Trainium is widely
used in the cloud~\cite{aws2026neuron230}.
Kernels written by AI are no longer toys either: Meta deploys KernelEvolve to
generate kernels for production models on NVIDIA and AMD GPUs and on its own
accelerators~\cite{liao2026kernelevolve}, and Kernel-Smith~\cite{du2026kernelsmith} has contributed
generated kernels upstream to SGLang and LMDeploy~\cite{lmdeploy2026}.
These kernels are written from scratch, by humans or agents, to target each
chip's lanes, tiles, and memory hierarchy.

\heading{How these kernels are checked today.}
As \S\ref{sec:intro} notes, a new kernel is checked against a reference
implementation of the same operation by differential testing.
This is the de facto practice in industry.
AITER's operator tests run each kernel and a PyTorch implementation on the same
random inputs and compare the outputs within a tolerance~\cite{rocm2026aiter};
AWS's NKI documentation teaches the same check with
\texttt{torch.allclose}~\cite{aws2026nkimatmul}; and KernelBench and agent
pipelines accept a generated kernel when it matches PyTorch on a few
inputs~\cite{ouyang2025kernelbench}.
The tolerance is chosen per test, and it varies from test to test.

\heading{An example.}
Consider \texttt{\_paged\_attn\_decode\_v2}, a paged-attention decode kernel in
AITER.
For some sequence lengths, the kernel includes the padded lanes of odd blocks in
the softmax, which changes the attention weights of the real tokens (bug~5 in
Table~\ref{tab:eval:bugs}).
Differential testing against a reference catches the bug on all 10 random inputs at
sequence lengths 6 and 33, but on none of them at length~3: whether the test fails
depends on a shape that the test author happened to pick.
Tightening the tolerance does not help either: after the bug is fixed, the correct
kernel fails the default tolerances of \texttt{torch.testing}.
And when the test does fail, it reports how far apart the outputs are, not why.
On the contrary,
\sys reports \vneq with a concrete input on which the two kernels compute
different expressions, and the same check proves the fixed kernel \veq.

\heading{The example is typical.}
The same three problems appear across our study (\S\ref{sec:eval:bugs}).
First, coverage: \sys found 13 bugs in AITER and NKI-library, all confirmed on
hardware, and the libraries' own test suites reach none of the 13 triggering
configurations.
Testing cannot enumerate all input shapes and values, nor all thread schedules, and
these bugs sit in the shapes and schedules it skips.
Second, the tolerance: set it strictly, and the fixed, correct kernels for four of
the bugs fail; set it loosely, and a buggy kernel passes AITER's tolerance of 0.05
while its result is off by 41\%.
Third, explanation: a failing test leaves the developer to decide whether a
difference is a bug or ``just AMD numerics,'' while a witness input answers that
question directly.

A checker that avoids these problems cannot simply extend existing equivalence
checkers~\cite{vu2026racer,dubey2025volta,biberstein2026dirigo}, which compare two
programs in one IR on NVIDIA GPUs.
A kernel and its reference across hardware share neither a source language (HIP~\cite{amd2026rocm},
Triton~\cite{tillet2019triton}, Gluon~\cite{triton2026gluon}, or NKI on one side; CUDA on the other) nor an IR (AMDGPU
LLVM IR or NISA MLIR against PTX), and because the kernel is not derived from the
reference, there is no correspondence between the two programs to exploit.
Section~\ref{sec:problem} defines the problem this leaves, and the rest of the paper
presents \sys, which solves it.
\begin{figure*}[t]
  \centering
  \resizebox{\textwidth}{!}{%
  \begin{tikzpicture}[x=1cm,y=1cm,font=\footnotesize]
    \def\cw{1.0}\def\rh{0.4}
    \fill[blue!12] (0,0) rectangle (\cw,2*\rh);
    \fill[blue!12] (0,3*\rh) rectangle (\cw,4*\rh);
    \foreach \i in {0,...,3} {
      \foreach \j in {0,...,3} {
        \draw[gray!60] (\i*\cw,\j*\rh) rectangle ({(\i+1)*\cw},{(\j+1)*\rh});
      }
    }
    \fill[blue!35] (0,2*\rh) rectangle (\cw,3*\rh);
    \draw[thick] (0,2*\rh) rectangle (\cw,3*\rh);
    \fill (0.5*\cw,2.5*\rh) circle (1.5pt);
    \draw[->] (0,0) -- (4*\cw+0.35,0);
    \draw[->] (0,0) -- (0,4*\rh+0.25);
    \begin{scope}[font=\scriptsize]
      \node[above left] at (-0.05,4*\rh-0.05) {$\pi_A \wedge \pi_B$};
      \node[left] at (-0.05,3.5*\rh) {$x_0{>}x_1 \wedge x_2{>}x_3$};
      \node[left,text=blue!70!black] at (-0.05,2.5*\rh) {$x_0{>}x_1 \wedge x_2{\le}x_3$};
      \node[left] at (-0.05,1.5*\rh) {$x_0{\le}x_1 \wedge x_2{\le}x_3$};
      \node[left] at (-0.05,0.5*\rh) {$x_0{\le}x_1 \wedge x_2{>}x_3$};
    \end{scope}
    \node[rotate=90,align=center] at (-2.4,2*\rh) {\cfr};
    \begin{scope}[font=\scriptsize]
      \node[left] at (-0.05,-0.22) {$K_A$ order};
      \node[left] at (-0.05,-0.5) {$K_B$ order};
      \foreach \i/\a/\b in {0/{T0,T1}/{T0,T1}, 1/{T0,T1}/{T1,T0}, 2/{T1,T0}/{T1,T0}, 3/{T1,T0}/{T0,T1}} {
        \node at ({(\i+0.5)*\cw},-0.22) {$\a$};
        \node at ({(\i+0.5)*\cw},-0.5) {$\b$};
      }
    \end{scope}
    \draw[blue!70!black,rounded corners=2pt] (0.12,-0.66) rectangle (\cw-0.12,-0.06);
    \node at (2*\cw,-0.88) {schedule pair $(s_A, s_B)$};
    \draw[->,thick] (4*\cw+0.25,3.6*\rh) node[right,align=left,font=\scriptsize]
      {checked by \sys:\\fixed scheduling\\$\times$ concolic execution}
      to[out=180,in=60] (0.65*\cw,2.85*\rh);
    \node[font=\footnotesize\bfseries] at (2*\cw,-1.28) {(a) general case};

    \begin{scope}[shift={(7.6,0)}]
      \def\cw{0.85}
      \fill[blue!35] (0,2*\rh) rectangle (4*\cw,3*\rh);
      \foreach \j in {0,...,3} {
        \draw[gray!60] (0,\j*\rh) rectangle (4*\cw,{(\j+1)*\rh});
      }
      \draw[thick] (0,2*\rh) rectangle (4*\cw,3*\rh);
      \fill (2*\cw,2.5*\rh) circle (1.5pt);
      \draw[->] (0,0) -- (4*\cw+0.35,0);
      \draw[->] (0,0) -- (0,4*\rh+0.25);
      \node[rotate=90,align=center] at (-0.35,2*\rh) {\cfr};
      \node[align=center] at (2*\cw,-0.4) {any schedule pair\\(all give the same values)};
      \node[font=\footnotesize\bfseries] at (2*\cw,-1.28) {(b) well-synchronized kernels};
    \end{scope}

    \begin{scope}[shift={(12.6,0)}]
      \def\cw{0.85}
      \fill[blue!35] (0,0) rectangle (\cw,4*\rh);
      \foreach \i in {0,...,3} {
        \draw[gray!60] (\i*\cw,0) rectangle ({(\i+1)*\cw},4*\rh);
      }
      \draw[thick] (0,0) rectangle (\cw,4*\rh);
      \fill (0.5*\cw,2*\rh) circle (1.5pt);
      \draw[->] (0,0) -- (4*\cw+0.35,0);
      \draw[->] (0,0) -- (0,4*\rh+0.25);
      \node[rotate=90,align=center] at (-0.35,2*\rh) {one region\\(all inputs)};
      \node at (2*\cw,-0.25) {schedule pair $(s_A, s_B)$};
      \node[font=\footnotesize\bfseries] at (2*\cw,-1.28) {(c) input-independent branches};
    \end{scope}
  \end{tikzpicture}}
  \vspace{-2ex}
  \caption{
    \small
    The equivalence plane.
    (a)~A toy example with two threads per kernel and four inputs, with branches on
    $x_0 > x_1$ and $x_2 > x_3$.
    \sys checks one \emph{box} (one square: a schedule pair and a \cfr) at a time, chosen by fixed scheduling. %
    The lighter boxes in the same column are the other regions under the same
    schedule, which additional seeds can reach.
    (b)~If both kernels are well-synchronized, every schedule pair computes the same values,
    so checking it once applies to all schedules.
    (c)~If no branch depends on input values, the plane has a
    single \cfr, and the checked box covers all inputs.
    }
  \label{fig:plane}
\end{figure*}
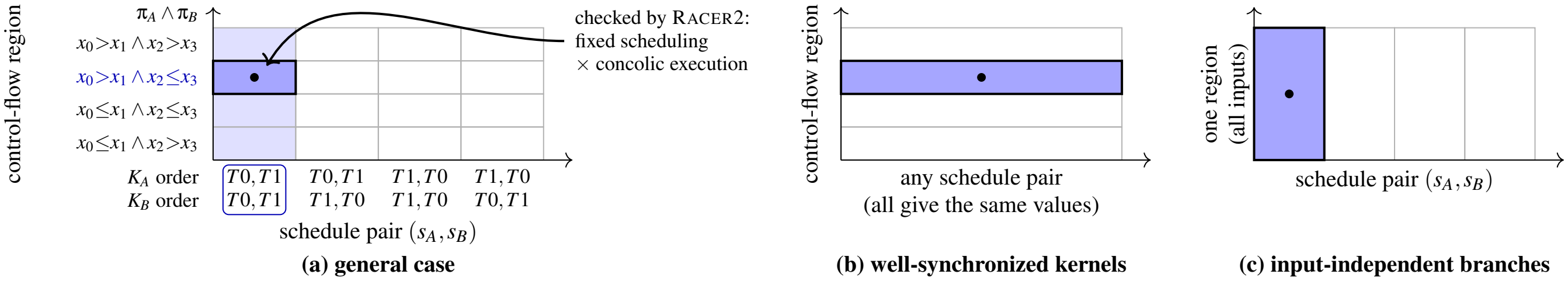

\section{Scoping Cross-Hardware Equivalence}
\label{sec:problem}

This section defines the problem \sys solves.
We first define equivalence between a kernel and its reference,
then lay out the equivalence space with
kernel schedules and \cfr{}s.
We then describe the scope of \sys with goals and non-goals.

\subsection{Defining Equivalence Across Hardware}
\label{sec:problem:def}

\heading{Kernels and references.}
The input to \sys is a pair of kernels: $K_A$, the kernel to check,
and $K_B$, a reference implementation. %
$K_A$ need not be derived from $K_B$; the two may be written in different languages,
by different people or agents, with different tiling and memory layouts.
Along with the pair, the user declares a \emph{\case}:
the launch configuration of each kernel,
the shapes and types of the inputs,
bounds on integer inputs,
and which output entries of $K_A$ correspond to which output entries of $K_B$.

\heading{Equivalence.}
Given such a pair, \sys compares what the kernels compute, not the bits they produce.
Each floating-point input is a symbolic variable representing a real number $\mathbb{R}$,
and each floating-point operation is the exact operation on real numbers;
a conversion between formats (for example, from \texttt{FP32} to \texttt{BF16}) leaves the exact value unchanged.
Under these semantics, every output entry $Y_K[i]$ of a kernel $K$ is a function of
the inputs $x$, and $K_A$ is equivalent to $K_B$ if
$Y_A[i](x) = Y_B[i](x)$ for every corresponding pair of entries and every input $x$
allowed by the \case.
This definition is what lets a checker ignore benign differences without a
tolerance: two kernels that add the same terms in a different order, or round
intermediates differently, compute the same function, whereas a kernel that
drops a term or reads the wrong element does not.

\heading{The equivalence plane.}
This definition treats each output entry as a single function of the inputs, but
a kernel's output also depends on two other things:
(a) the order in which its threads
run, and (b) the control flow each thread follows.
We picture them as the two axes of a plane (Figure~\ref{fig:plane}).
The x-axis is the \emph{schedule pair} $(s_A, s_B)$: one interleaving of $K_A$'s
threads and one interleaving of $K_B$'s threads.
The y-axis is the \emph{\cfr}: a set of inputs that send every thread down the same
control flow.
Different threads may take different paths, but for every input in a \cfr, each
thread takes the same path it takes for every other input in that region.
\Cfrs exist because kernels may branch, select, and compute addresses based on input
values: a top-$k$ kernel takes a different path when the largest element moves, and
a router sends a token to different experts when scores change.
Note that $K_A$ and $K_B$ may divide the inputs into \cfrs differently, and
we consider the intersection of a region of $K_A$ with a region of $K_B$.

In this equivalence plane, a \emph{box} is one schedule pair combined with one \cfr; within a box,
each output entry is a \emph{single expression} over the inputs.
Full equivalence requires the two kernels to agree in every box of the plane.

\heading{The problem: equivalence within one box.}
\sys verifies equivalence within one box.
Given a schedule pair $(s_A, s_B)$ and a \cfr $R$, \sys decides whether
\[
  \forall x \in R:\quad Y_A[i](x) = Y_B[i](x)
\]
holds for every pair of corresponding output entries, where $K_A$ runs under $s_A$
and $K_B$ under $s_B$.
Note that verifying one box is much stronger than a test.
A test checks one input; a box contains every input in a \cfr, often an infinite
set, and a single check covers all of them.
Two questions remain: which box to check, and how to check it.

\subsection{Choosing and Checking Boxes via \sys}
\label{sec:problem:cell}

\sys picks the box with two techniques, one per axis.

For the schedule pair, \sys's executors run their kernels under one \emph{fixed
schedule}: threads advance from one synchronization point to the next in a fixed
order, and no thread passes a barrier until every thread that must reach it has
arrived (\S\ref{sec:sym_executors} gives the schedule for each chip).
One schedule per kernel is enough when the kernel is \emph{well-synchronized}~\cite{sharma2015verification}:
every synchronization operation matches the same partner in every execution, and no two
threads access the same location without an ordering between them.
In such a kernel, every read obtains its value from the same write under any
schedule, so all schedules compute the same outputs.
\sys assumes well-synchronized kernels; checking well-synchronization is a
complementary problem addressed by race detectors and synchronization
verifiers~\cite{wu2026sentryward,qiang2026tensorlean}.

For the \cfr, \sys uses \emph{concolic execution}~\cite{godefroid2005dart,sen2005cute}:
alongside the symbolic inputs, it
draws a concrete seed $\sigma$, and $\sigma$ decides every data-dependent branch,
selection, and address as the kernel executes.
Each decision is recorded as a condition on the inputs, and the conjunction of these
conditions is the path condition $\pi_A$ or $\pi_B$.
The box's region is then $R = \{x \mid \pi_A(x) \wedge \pi_B(x)\}$: every input that
drives both kernels down the same paths as $\sigma$.
\sys checks one control-flow region per seed and can be rerun with additional seeds to cover more regions.

\heading{Checking a box.}
Once the box is fixed, \sys returns one of three verdicts for it.
\veq means the two kernels agree on every corresponding output entry for all inputs in $R$.
\vneq means \sys found a concrete input in $R$ on which some pair of entries
differ, and reports it as a witness.
\vunknown means \sys could neither prove nor refute equivalence within its time budget.

Producing these verdicts is hard for four reasons, which shape the design of \sys
(\S\ref{sec:design}).
First, the two kernels share no IR, memory model, or thread model, so equivalence
must be stated over the values they compute rather than their instructions.
Second, the check must accept benign differences, such as reordered sums, format
conversions, and recognized approximations of $\exp$ or $\mathrm{rsqrt}$, while
rejecting any change to the computed function, however small.
Third, verdicts must be sound: \vneq only with a witness, and \veq only with a proof.
Fourth, the check must scale: a kernel has thousands of output entries, and each can
be a large expression that mixes polynomials with $\exp$, $\log$, square roots, and maxima.

\heading{Scope.}
\sys's contributions lie in checking the equivalence for \emph{one box, efficiently and across hardware}.
Three questions remain outside its scope.
First, \sys does not check that a kernel is well-synchronized or free of data races;
it assumes so, because existing tools~\cite{wu2026sentryward,qiang2026tensorlean}
address that question,
and \sys can leverage their results.
Second, \sys checks \cfr{}s using concolic execution,
and is therefore subject to path explosion, which may cause it to time out.
Third, \sys checks a kernel against its reference, not against a specification: if
the reference is wrong in the same way, \sys will not notice.

\begin{figure*}[t]
  \centering
  \includegraphics[width=\textwidth]{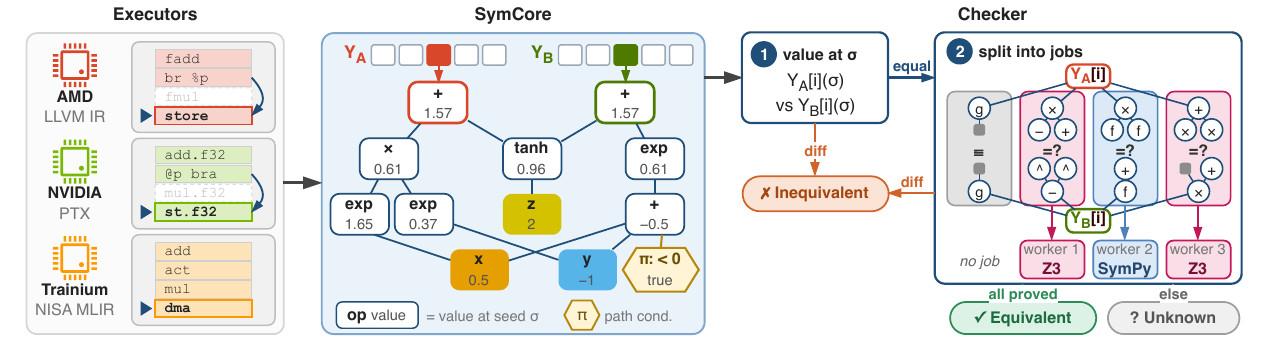}
  \caption{Overview of \sys.
    A symbolic executor per hardware runs each kernel concolically.
    Executed instructions build an exact, canonical, hash-consed graph in
    \shared in which every node also has a value at $\sigma$
    and each branch decision is a path-condition node $\pi$ of the same
    graph (here $x+y<0$, true at $\sigma$). For each pair of entries, the checker \circled{1} compares
    the values at $\sigma$, and \circled{2} if they are equal, splits the two graphs into jobs:
    identical parts need no job, and the other parts go to workers running Z3 or SymPy.}
  \label{fig:design-overview}
\end{figure*}

\section{\sys Overview}
\label{sec:design}

\sys checks whether an AI kernel written for one accelerator computes the same
mathematics as a reference kernel, typically the NVIDIA one.
Figure~\ref{fig:design-overview} shows the resulting three-stage pipeline:
per-chip symbolic executors (\S\ref{sec:sym_executors}) build a shared
expression graph in \shared (\S\ref{sec:backend:symcore}), and an equivalence
checker (\S\ref{sec:backend:checker}) compares all paired output entries.
Making this pipeline work across hardware vendors requires overcoming two
challenges.

\heading{Challenge 1: Comparing kernels across incompatible hardware IRs.}
A natural first instinct is to avoid low-level hardware IRs altogether and
compare kernels at a shared high-level representation (PyTorch or Triton) before hardware lowering.
This fails for two reasons.
First, kernel frontends fragment even within a single vendor: production kernels
are written directly in CUDA, HIP, Triton, Gluon, or NKI, so no single
high-level IR covers them all, whereas every frontend on a given chip funnels
into one post-lowering IR (PTX on NVIDIA, AMDGPU LLVM IR on AMD, and
NISA MLIR on Trainium).
Second, comparing above lowering forces the checker to trust vendor
compilers and lowering passes (such as Triton's AMD backend, ROCm, and the NKI
compiler), rather than verifying the code that actually runs on the chip.

Dropping to post-lowering IRs solves frontend coverage and removes compiler
trust, but creates an immediate obstacle: the three IRs share no instructions,
no memory hierarchy, and not even a thread model.
NVIDIA PTX executes 32-lane warps with shared memory and asynchronous mbarriers;
AMD AMDGPU LLVM IR executes 64-lane waves over an LDS scratchpad; and Trainium's
NISA MLIR drives 2D tile engines over SBUF and PSUM with no threads at all.
Aligning instructions or translating these IRs into a single common IR is
intractable.

\emph{Insight: meet at values, not instructions.}
Rather than aligning programs, \sys isolates all hardware-specific execution,
memory, and synchronization rules inside independent per-chip symbolic
executors (\S\ref{sec:sym_executors}).
The executors share no instruction semantics and meet only at mathematical
\emph{values} in one shared expression graph, \shared
(\S\ref{sec:backend:symcore}).
This decouples hardware modeling from equivalence checking: adding a new
accelerator adds a new executor emitting \shared nodes, leaving \shared and the
checker unchanged.

Even at the value level, however, cross-hardware kernels almost never agree
bit-for-bit in IEEE floating-point: a 64-lane AMD reduction and a 32-lane NVIDIA
reduction sum terms in different orders, and chips convert intermediates through
\texttt{bf16}, \texttt{fp16}, \texttt{tf32}, or \texttt{fp8} differently.
Modeling IEEE arithmetic faithfully would flag nearly every valid cross-vendor
port as inequivalent, while relaxing it with a numeric tolerance would recreate
differential testing's blind spot.
\shared therefore lifts floating-point operations to \emph{exact reals}
and constructs associative sums and products in \emph{canonical} form.
A 64-lane AMD reduction and a 32-lane NVIDIA reduction over the same inputs 
thus collapse into the exact same \shared node, 
whereas a logic bug such as a dropped tail element or an included
padding entry changes the expression itself regardless of how small its numeric
effect is.
By default, \sys also normalizes a small,
audited set of recognized hardware math lowerings and constants (such as GPU
\texttt{exp} lowered through \texttt{exp2} with a rounded $\log_2 e$, or
standard \texttt{libdevice}~\cite{nvidia2026libdevice} approximations) to their exact mathematical
functions.

\heading{Challenge 2: Proving large mixed expressions when no single solver can.}
Once both executors finish, \shared holds an exact expression for every output
entry---often thousands of entries, each combining thousands of inputs.
Prior equivalence checkers build expressions directly inside an existing solver
or computer algebra system---SymPy~\cite{sympy} in Racer~\cite{vu2026racer} or
Z3~\cite{demoura2008z3} in DIRIGO~\cite{biberstein2026dirigo}---and hand each
paired output entry whole to that tool.
Across hardware, this breaks in two ways.
The first is \emph{redundant per-entry work}: AI kernels heavily reuse row-level
intermediates (row maxima, variances, sums of exponentials), and handing each
output entry whole to a solver or CAS repeats work on those shared terms across
thousands of entries---SymPy's traversals do not memoize shared nodes, and a
separate Z3 query per entry repeats preprocessing of the shared terms.
The second is \emph{mixed-theory expressions}: a single normalization or
attention entry mixes large polynomial sums with transcendental functions
($\exp$, $\log$, $\tanh$, $\sqrt{\cdot}$).
Z3 handles large real polynomial identities well but treats $\exp$ and $\log$ as
uninterpreted, so it cannot prove cross-vendor identities such as
$e^{x}e^{y}=e^{x+y}$ or $2^{t/\ln 2}=e^{t}$ (when one kernel uses \texttt{exp2}
and the other \texttt{exp}); SymPy knows those identities but chokes on large
polynomial expansions.

\emph{Insight: own a hash-consed DAG, refute at $\sigma$, and split within each
cell.}
\sys owns its expression graph in \shared (\S\ref{sec:backend:symcore}) instead
of building expressions inside a solver.
This keeps solvers completely off the execution path and enables three
mechanisms in the equivalence checker (\S\ref{sec:backend:checker}):
\begin{CompactEnumerate}
  \item \textbf{Hash-consed structural sharing.}
    \shared interns every node in a directed acyclic graph, storing shared
    subexpressions once across entries and across kernels.
    Seed values, structural comparisons---such as $\tanh(z)$ in
    Figure~\ref{fig:design-overview} and canonicalized reductions---and proofs
    over abstracted atoms are computed once and reused across entries,
    discharging identical subgraphs with zero solver calls.

  \item \textbf{Exact seed refutation (\circled{1}).}
    Before invoking any solver, the checker evaluates every pair of output
    entries at $\sigma$.
    Any disagreement immediately returns \vneq with $\sigma$ as a concrete
    witness, so solvers never spend time trying to refute buggy kernels.

  \item \textbf{Split equality prover (\circled{2}).}
    For pairs that agree at $\sigma$, the checker cuts \emph{within} each cell.
    It abstracts maximal non-algebraic atoms ($\exp$, $\log$, $\max$, \ldots)
    into fresh variables---proving paired atoms via SymPy-first, congruence, or
    an extrema normal form---and proves the remaining algebraic skeletons across
    a parallel worker pool that calibrates Z3-first versus SymPy-first on the
    fly, exploiting real-number identities made valid by exact arithmetic.
\end{CompactEnumerate}

\section{Symbolic Executors}
\label{sec:sym_executors}

\sys provides one symbolic executor per hardware target, running each kernel's
native IR on the CPU with its own memory and synchronization model.
The executors construct every value through \shared's constructors~(\S\ref{sec:backend:symcore}); they resolve every data-dependent branch concolically using a shared seed $\sigma$, and record each decision as a path-condition node $\pi$.

\subsection{Concolic Execution}
\label{sec:executors:concolic}

Every floating-point input entry becomes a fresh real symbol, and every integer
input entry becomes a fresh integer symbol.
Kernels, however, also make decisions on data: a branch on a comparison, a
\texttt{select}, an address computed from an index tensor, or a rounding step.
A symbolic expression alone cannot decide them.
\sys therefore executes \emph{concolically}: alongside the symbols it draws one
concrete seed $\sigma$, and $\sigma$ decides every data-dependent branch at the point where the kernel makes it.
Every node in \shared therefore also carries a value at $\sigma$.
Real inputs are seeded with small signed rationals (multiples of $2^{-16}$ in
$[-1,1]$); integer inputs are drawn below their declared bound.

\heading{Path conditions.}
Each decision is recorded as a relation node $\pi$ of the same expression graph,
true at $\sigma$.
In Figure~\ref{fig:design-overview}, a branch on $x+y<0$ adds the node $\pi$ on
top of the existing node $x+y$.
The conjunction of these nodes is the run's path condition.
One run therefore covers a whole family of inputs: every input that satisfies
the path condition follows the same path and produces the same output
expressions.

\heading{Deciding a condition exactly.}
To follow $\sigma$, an executor must know the sign of an expression at $\sigma$,
and that expression can contain $\exp$, $\log$, or square roots.
\sys first tries exact evaluation (rational arithmetic, structural identity, and
bounded sign proofs).
If that fails, it computes a \emph{certified} interval that encloses the exact
value at 80 decimal digits of precision, and accepts a sign only when the
interval excludes zero; otherwise it retries at 160 and 320 digits.
Please refer to the Supplementary for detail.

\subsection{Hardware Targets}
\label{sec:executors:targets}

\begin{figure}[t]
  \centering
  \includegraphics[width=\columnwidth]{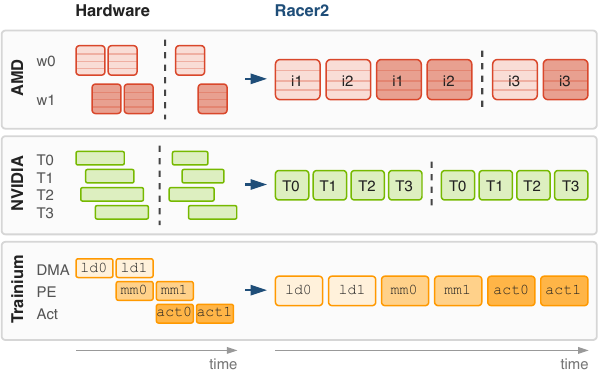}
  \caption{Fixed execution order per target (right) versus illustrative
    hardware interleavings (left); dashed lines are barriers.
    AMD runs waves in order using wave-time across lanes; NVIDIA runs threads
    serially up to barriers or collectives; Trainium runs NISA operations in
    compiler-listed order.}
  \label{fig:fixed-schedules}
\end{figure}

We model each executor with one fixed, chip-appropriate
execution order (Figure~\ref{fig:fixed-schedules}).

\heading{AMD.}
The AMD executor runs AMDGPU LLVM IR targeting gfx942 (wave64), compiled from
HIP, Triton, or Gluon.
It executes workgroups sequentially in a fixed order and runs each wave in
\emph{wave-time}: the lanes of a wave at the smallest wave-time key execute
their instruction together, waves within a workgroup advance up to workgroup
barriers before resuming in order, and atomics execute immediately.
It models workitems grouped into 64-lane waves, the LDS scratchpad, cross-lane
operations, SSA values with $\phi$ selection along the executed path, and LLVM's
pointers. %

\heading{NVIDIA.}
The NVIDIA executor runs PTX, compiled from CUDA, Triton, or Gluon.
It executes CTAs sequentially in a fixed order; within a CTA, threads run one
after another in increasing order until they return or reach a barrier or
rendezvous (CTA barriers, warp collectives, or mbarrier waits), ready threads
resume in FIFO order, and atomics execute immediately.
It models threads, 32-lane warps, and CTAs, shared memory, warp collectives
(shuffles and votes), CTA barriers, and asynchronous data movement
(\texttt{cp.async}, bulk tensor copies, and mbarriers).
Asynchronous copies and matrix operations publish their effects at modeled
completion points; reads of a pending destination and misuse of an mbarrier are
checked rather than assumed away.

\heading{Trainium.}
The Trainium executor runs NKI kernels after the NKI compiler has optimized,
allocated, and scheduled them, in the NISA dialect of MLIR extracted with a
pinned native tool.
Because the compiler has already scheduled the MLIR body with explicit
dependencies, the executor runs each engine operation to completion in listed
order---a valid sequentialization of the hardware schedule when free of engine
races---rather than modeling concurrent overlap across engines.
It models typed accesses to SBUF and PSUM tiles, allocation lifetimes, and the
completion of each engine operation.
Its scope is one trn2 invocation with \texttt{lnc=1}; \sys does not execute
lower-level BIR or NEFF artifacts.
\section{Backend: \shared and Checkers}
\label{sec:backend}
\subsection{\shared: The Shared Symbolic Layer}
\label{sec:backend:symcore}

\shared is the center of \sys.
Because the three IRs disagree on instructions, memory spaces, and
synchronization, the executors meet only at \emph{values} in one shared
representation.
Prior equivalence checkers build that representation inside an existing solver
or computer algebra system: Racer represents every expression in
SymPy~\cite{sympy} and calls Z3~\cite{demoura2008z3} only when SymPy cannot
decide an entry~\cite{vu2026racer}; DIRIGO encodes its formulas for Z3, leaving
transcendental functions uninterpreted~\cite{biberstein2026dirigo}.
Either way, the whole output entry goes to one tool at a time.
Yet the two tools are complementary: Z3 is fast on large polynomial identities
but cannot reason about $\exp$ or $\log$, whereas SymPy knows such identities
but is slow on large expansions (\S\ref{sec:backend:checker}).
\sys therefore owns its representation.
Owning it keeps solvers off the execution path, allows the checker to split each
equality into parts suited to different solvers, and enforces three properties
that make cross-hardware comparison tractable: the graph is exact, canonical,
and hash-consed.

\heading{Building the graph.}
The executors build the graph as they run.
Every instruction that computes a value calls a \shared constructor whose
operands are existing nodes, producing a directed acyclic graph whose roots are
the output entries and the path-condition nodes (Figure~\ref{fig:design-overview}).

\heading{Exact.}
\sys compares the mathematical meaning of kernels.
Numbers in \shared are exact rationals, and a floating-point addition,
multiplication, or division constructs the exact real sum, product, or quotient
of its operands.
A conversion between floating-point formats (f32 to bf16 or f16, to tf32, or to
and from FP8 formats) is the identity on the exact real value; \sys counts the
FP8 and tf32 conversions treated this way and reports the count with the
verdict.
Two kernels that differ \emph{only} in rounding (rounding mode, saturation, or
intermediate format) are equal under this model, while two values that differ
before rounding remain unequal even when hardware would round them to the same
number.

\heading{Canonical.}
Nodes are built only through canonical constructors: sums and products are
flattened and their arguments are sorted by a fixed order on nodes.
For example, $(x_1 + x_2 + x_3 + \cdots)$ and
$(x_1 + x_3 + \cdots) + (x_2 + x_4 + \cdots)$ construct the exact same
canonical sum.
Constructors intentionally stop at these cheap, non-expanding rewrites
(flattening, sorting, and constant folding) because they run on every
intermediate value, most of which never reach a comparison.
Algebraic and transcendental identities---such as $e^{x}e^{y} = e^{x+y}$ in
Figure~\ref{fig:design-overview}---can blow up expression size and may depend on
operand domains, so \sys defers them to the checker and applies them only to
output entries whose seed values agree but whose graphs still differ.

\heading{Hash-consed.}
Every node is \emph{interned}: before allocating a node, \shared checks for an
existing node with the same kind, arguments, and name, and returns it if one
exists.
A structural hash narrows the lookup, while interning compares full structure
so a hash collision can never equate two distinct expressions.
Equal subexpressions are therefore stored once regardless of how many output
entries reference them, and identical subgraphs---such as $\tanh(z)$ in
Figure~\ref{fig:design-overview}---are recognized structurally without a solver.
Within one graph, equality of two nodes is a pointer comparison; across the two
kernels' graphs, it is a memoized structural comparison.
\subsection{Equivalence Checking}
\label{sec:backend:checker}

When both kernels finish executing, the checker holds the roots of all declared
output entries (across all output tensors) and both path conditions.
Each pair of entries passes through two stages
(Figure~\ref{fig:design-overview}): exact evaluation at the seed $\sigma$ and
the split equality prover.

\heading{\circled{1} Value at the seed.}
The checker first compares every pair of output entries at $\sigma$.
Exact rational values are compared directly; other pairs are enclosed in
certified intervals at 80 decimal digits.
If the values differ, or the certified intervals are disjoint, checking ends
with \vneq, and $\sigma$, the entry index, and the two values form the concrete
witness.
Because $\sigma$ satisfies both path conditions, the witness is a concrete input
on which the two kernels' expressions disagree.

\heading{\circled{2} Split equality prover.}
When the values at $\sigma$ agree, the checker must prove the two entries equal
for every input on the executed path.
A real entry is often a large expression: a normalization layer, for instance,
combines thousands of inputs through sums, products, square roots, and
exponentials.
Sending such an entry whole to a single solver fails in two ways.
A computer algebra system such as SymPy knows the identities kernels rely on
(such as $e^{x}e^{y} = e^{x+y}$, or $2^{t/\ln 2} = e^{t}$ when one kernel uses
\texttt{exp2} and the other \texttt{exp}), but it is slow on large polynomial
expansions: on the variance of a \lnWidth-element layer-norm row, computed
two-pass by one kernel and one-pass ($\mathrm{E}[x^2]-\mathrm{E}[x]^2$) by the
other, SymPy does not finish within \lnSympyBudgetMin minutes, while Z3 proves
the two equal in \lnZthreeS\,s.
An SMT solver such as Z3 handles larger real polynomial arithmetic, but it
treats $\exp$ and $\log$ as uninterpreted functions and cannot prove those
identities.
For instance, AITER's MoE sigmoid computes $1/(1+e^{-x})$ with \texttt{expf} on
AMD, while vLLM's kernel uses \texttt{\_\_expf}, which compiles to $2^{-x/\ln 2}$ in PTX;
SymPy proves the two equal in milliseconds, and Z3 cannot.
The split prover therefore cuts each equality into small sub-questions and dispatches each job to the solver most likely to solve it.

Specifically, the prover separates each side into \emph{algebra} (sums,
products, integer powers, numbers, and input symbols) and maximal non-algebraic
\emph{atoms} (everything else: $\exp$, $\log$, $\tanh$, $\max$, fractional
powers, \ldots).
Structurally identical parts need no job.
For the remaining atoms, the prover pairs atoms across the two sides that may be
equal, proves each pair and replaces each class of
proved-equal atoms with one fresh variable.
What remains of each side is an algebraic \emph{skeleton}, and the entry is
proved equal if the two skeletons are equal.
Choosing which atoms to pair is a search problem: values at $\sigma$ and at a
few random points guide candidate pairing (and can reject a mismatched
skeleton), but they only propose pairs---an atom joins an equivalence
class only after a proof.

\heading{Parallel dual-engine dispatch.}
Jobs run in a pool of worker processes so checking parallelizes across entries
and sub-questions.
Rather than partitioning cells statically into ``SymPy cells'' and ``Z3 cells,''
every worker can invoke both engines, and the checker chooses which engine runs
first for each job.
Jobs over function atoms ask SymPy first.
For algebraic jobs, the better engine depends on the kernel, so the checker
calibrates on the fly: on the first round with enough algebraic jobs, it runs a
few in both orders under a short budget and keeps the faster order (defaulting
to Z3 first until calibrated).
In all cases, the first engine receives at most half of a job's budget, leaving
the remainder for the second engine if needed.
Any entry that cannot be split goes whole to Z3.

\section{Evaluation}
\label{sec:eval}

We evaluate \sys on kernels from production libraries for AMD GPUs and AWS Trainium, each compared
against an NVIDIA kernel that implements the same operation. Our evaluation answers four questions:

\begin{itemize}
  \item Can \sys uncover real bugs in production AMD and Trainium kernels, and what causes non-bug
        disagreements? (\S\ref{sec:eval:bugs})
  \item Can \sys verify AI-generated kernels that pass differential testing?
        (\S\ref{sec:eval:ai})
  \item Does \sys scale to production cross-hardware kernel libraries, and what limits its coverage?
        (\S\ref{sec:eval:coverage})
  \item What is \sys's verification runtime, and how does cost break down across execution,
        compilation, and equivalence checking? (\S\ref{sec:eval:cost})
\end{itemize}

\heading{Implementation.}
\sys has 181K lines of Python and C++, excluding tests: the AMD, NVIDIA, and
Trainium executors have 30K, 35K, and 29K; \shared 45K (33K in C++); the split
checker 6K; and the shared concolic driver and recognized approximations 36K.
We built \sys with the assistance of AI coding agents (Claude Code~\cite{anthropic2026claudecode}),
which also helped assemble the evaluation corpus: finding each source
kernel's NVIDIA counterpart and writing case declarations.

\heading{Kernel corpus.}
We evaluate 605 production source kernels---480 from AITER, AMD's kernel library for LLM inference
(HIP, Triton, Gluon, and FlyDSL~\cite{amd2026flydsl} kernels compiled for gfx942), and 125 from NKI-library, AWS's
kernel library for Trainium (NKI kernels compiled for trn2)---totaling 6,564 \emph{cases}
(configurations of a kernel with shapes, dtypes, modes, and a declared launch and output
correspondence). Each source kernel is paired with one NVIDIA counterpart implementing the same
operation across 22 (AMD) and 18 (Trainium) NVIDIA libraries, including vLLM, SGLang, TensorRT-LLM,
FlashInfer, CUTLASS~\cite{nvidia2026cutlass}, and PyTorch. Table~\ref{tab:eval:corpus} summarizes the evaluated corpus.

\begin{table}[t]
\centering
\footnotesize
\setlength{\tabcolsep}{4pt}
\begin{tabular}{@{}lrrr@{}}
\toprule
 & \shortstack[r]{AMD$\leftrightarrow$\\NVIDIA} & \shortstack[r]{NKI$\leftrightarrow$\\NVIDIA} & Total \\
\midrule
\textbf{Source kernels evaluated} & \textbf{480} & \textbf{125} & \textbf{605} \\
\textbf{Cases (configurations)} & \textbf{4,672} & \textbf{1,892} & \textbf{6,564} \\
NVIDIA libraries & 22 & 18 & -- \\
\bottomrule
\end{tabular}
\caption{Evaluated kernel corpus. Each source kernel is paired with one NVIDIA counterpart.}
\label{tab:eval:corpus}
\end{table}

\heading{Configuration.}
Every case runs with the same settings: a fixed random seed for the concolic input, the
exact-real expression comparison (\S\ref{sec:design}), a 600\,s execution budget per
side and a 120\,s comparison budget, and the split checker with 32 worker processes. All runs use one
server with two Intel Xeon Platinum 8488C CPUs (192 hardware threads) and 2\,TB of memory; 64 cases
run at a time, each capped at 64\,GB. No GPU or Trainium device is used. The whole corpus was run in
one campaign on the same engine version.

\subsection{Finding Bugs in Production Kernels}
\label{sec:eval:bugs}

\heading{Overview and bug catalog.}
\sys uncovered 13 real bugs across 12 distinct production kernels---eight in AITER (AMD) and five in
NKI-library (Trainium; \texttt{\_paged\_attn\_decode\_v2} has two bugs and \texttt{router\_topk}
appears in two copies), grouped by defect class in Table~\ref{tab:eval:bugs}.
All eight AITER bugs are caught via cross-hardware \vneq witnesses against NVIDIA references, whereas
the five NKI bugs are surfaced by \sys's Trainium frontend and executor checks (uninitialized outputs
or trace/compile failures) before comparison.
Nine bugs have been reported upstream (four pending).

\begin{table*}[t]
\centering
\scriptsize
\setlength{\tabcolsep}{4pt}
\begin{tabular}{@{}rlllll@{}}
\toprule
\# & Lib & Kernel & Defect & Found as & Status \\
\midrule
\multicolumn{6}{@{}l}{\emph{Class 1: Wrong values at specific shapes (6 bugs)}} \\
1 & AITER & \texttt{\_fused\_reduce\_rms\_fp8\_group\_quant} & second mask uses first width; OOB load & \vneq & reported \\
2 & AITER & \texttt{fused\_rearrange\_sigmoid\_gated\_delta\_rule} & per-token gate stride wrong (\texttt{is\_kda}) & \vneq & reported \\
3 & AITER & \texttt{radix\_topk\_one\_block} & row-window start ignored & \vneq & reported \\
4 & AITER & \texttt{topk\_softplus} / \texttt{topk\_gating} & last partial expert vector skipped & \vneq & reported \\
5 & AITER & \texttt{\_paged\_attn\_decode\_v2} & padded odd-block lanes in softmax & \vneq & reported \\
6 & AITER & \texttt{\_paged\_attn\_decode\_v2} & partition restarts at block 0 & \vneq & reported \\
\midrule
\multicolumn{6}{@{}l}{\emph{Class 2: Unwritten outputs or out-of-bounds writes (3 bugs)}} \\
7 & AITER & \texttt{\_fused\_qk\_rope\_cat\_and\_cache\_mla} & head-major gate mismatch; OOB store & \vneq & reported \\
8 & NKI & \texttt{router\_topk} (2 copies) & eager top-$k$ affinities never written & uninit.\ output & reported \\
9 & NKI & \texttt{sparse\_attention\_indexer} (\texttt{topk\_over\_score}) & only $16\lfloor k/16\rfloor$ slots written & uninit.\ output & reported \\
\midrule
\multicolumn{6}{@{}l}{\emph{Class 3: Thread-order race (1 bug)}} \\
10 & AITER & \texttt{matrixMultiplyShared} & missing shared-memory tile barrier & \vneq & pending \\
\midrule
\multicolumn{6}{@{}l}{\emph{Class 4: Kernel fails before producing output (3 bugs)}} \\
11 & NKI & \texttt{output\_projection\_tkg} & wrong guard returns \texttt{None} & trace error & pending \\
12 & NKI & \texttt{cascaded\_max} & division by zero for vocab $<128$ & trace error & pending \\
13 & NKI & \texttt{\_conv3d\_core} & heap plan ignores alignment & compile OOM & pending \\
\bottomrule
\end{tabular}
\caption{Production bugs found by \sys, grouped by defect class. All 13 bugs are confirmed on
hardware (MI300X or \texttt{trn2}); shipped library tests reach 0/13 triggers.
``Status'': reported upstream (9) or pending disclosure (4).}
\label{tab:eval:bugs}
\end{table*}

\heading{Bug classes.}
The 13 defects fall into four root-cause classes across both accelerators.

\emph{Wrong values at specific shapes (rows~1--6).}
Six AITER bugs stem from tail masks, strides, or partition boundaries that trigger only on specific
shapes or flags: reusing the first input's width for the second mask (causing an out-of-bounds load
in row~1), computing the wrong per-token gate stride under \texttt{is\_kda} (row~2), ignoring the
row-window start (row~3), skipping the last partial expert vector (row~4), and including padded
odd-block lanes in softmax or restarting partitions at block~0 in \texttt{\_paged\_attn\_decode\_v2}
(rows~5--6). \sys flags every one as \vneq with a concrete witness against an unchanged NVIDIA
counterpart.

\emph{Unwritten outputs and out-of-bounds writes (rows~7--9).}
Three bugs leave output elements unwritten or overwrite memory past the buffer. In AITER's MLA
kernel (row~7), a head-major indexing mismatch writes token~1 instead of head~1 of token~0, leaves a
cell unwritten, and writes past the wrapper's allocation (\vneq and out-of-bounds store). In
NKI-library, \texttt{router\_topk} (row~8) copies never-written on-chip memory (SBUF) into the
output under default flags (\texttt{router\_pre\_norm=True, norm\_topk\_prob=False}), and
\texttt{topk\_over\_score} (row~9) writes only $16\lfloor k/16\rfloor$ of $k$ top-$k$ positions,
dropping up to 15 and writing nothing at $k{=}8$; \sys flags both uninitialized
outputs before any comparison.

\emph{Thread-order race (row~10).}
\texttt{matrixMultiplyShared} omits a barrier after each shared-memory tile so the next tile can
overwrite the current one. Although \sys assumes well-synchronized kernels (\S\ref{sec:problem:cell}), 
its fixed execution order exposes this overwrite as a
mathematical mismatch (\vneq at $K{=}33$).

\emph{Pre-output failures (rows~11--13).}
Three NKI-library kernels fail during tracing or compilation once a non-default configuration is
reached: a wrong guard returning \texttt{None} when \texttt{OUT\_IN\_SB=True} (row~11), division by
zero for vocabulary $<128$ (row~12), and an unaligned heap plan causing out-of-memory on small
shapes (row~13). \sys catches all three without needing an NVIDIA
counterpart.

\heading{Comparison with differential testing.}
Even when pointed directly at each bug's triggering configuration on MI300X and \texttt{trn2}
(10 random inputs per bug; 1,000 launches per shape for row~10, 200 at $K{=}1024$), differential testing still misses or flakes
on bugs across the first three classes.
For wrong-value bugs, row~2 passes AITER's 0.05 tolerance at $T{=}2, K{=}V{=}2$ (absolute error
0.049, 41\% relative error), yet fixed kernels for rows~2, 5, 6, and~7 all fail
\texttt{torch.testing} defaults---no single numerical tolerance both avoids false positives and
catches real bugs.
Row~1's out-of-bounds read is silent on MI300X (0/10), and fresh small allocations read as zero on
both MI300X and \texttt{trn2}, masking unwritten-output corruption (0/10 detected).
Finally, row~10's missing barrier is shape-dependent on MI300X: 1000/1000 launches fail at $K{=}33$
and 1/200 at $K{=}1024$, versus 0/1000 at $K{=}64$ and $K{=}2048$.
Experimental setup and per-bug results (including rows~4, 5, and~11--13) appear in Supplementary
Material (\S S6).

\heading{Non-bug disagreements.}
An \vneq verdict certifies that two kernels compute different expressions on a concrete witness
input; it is not by itself a bug claim. Beyond the bug kernels, we triaged the non-bug \vneq
verdicts into four primary causes (Table~\ref{tab:eval:neq}; six additional kernels remain under
triage). Roughly two-thirds of the classified kernels (66 of 97) reflect \emph{genuine semantic
differences between independently written libraries} rather than false positives: 38 stem from
intentional library convention differences (such as AITER adding $10^{-6}$ to a softmax denominator,
using an FP8 scale maximum of 240 versus 224, or applying a different top-$k$ tie-breaking rule), and
28 differ by less than $10^{-6}$ relative due to rounded constants or hardware approximations not
yet covered by \sys's recognized-approximation rules. Witness properties also aid triage: 406 of the 715 \vneq cases have a relative gap below
$10^{-6}$ (none of which is a bug or bug candidate), while the remaining 309 have larger gaps,
including 81 with integer witnesses (mostly library convention differences rather than bugs). The remaining 31 kernels stem from reusable \sys modeling rules (17 kernels /
197 cases, such as a finite $-\infty$ sentinel) or cross-library declarations that pair different
fusion stages (14 kernels / 65 cases). 

\begin{table}[t]
\centering
\footnotesize
\setlength{\tabcolsep}{4pt}
\begin{tabular}{@{}lrr@{}}
\toprule
Cause of the disagreement & Kernels & Cases \\
\midrule
Library convention difference & 38 & 258 \\
Rounded constant or approximation & 28 & 158 \\
Modeling artifact of \sys & 17 & 197 \\
Declaration compares different stages & 14 & 65 \\
\midrule
\textbf{Total classified} & \textbf{97} & \textbf{678} \\
\bottomrule
\end{tabular}
\caption{Classified non-bug \vneq kernels by reviewed cause (six remaining kernels under triage are
omitted pending final classification).}
\label{tab:eval:neq}
\end{table}

\subsection{Verifying AI-Generated Kernels}
\label{sec:eval:ai}

Because AI coding agents are increasingly used to port kernels to new accelerators, we evaluate
whether \sys can formally verify agent-generated Trainium kernels against an NVIDIA reference.

\heading{Benchmark and kernel generation.}
We use all 100 level-2 problems from KernelBench~\cite{ouyang2025kernelbench}, each a short PyTorch
program chaining a convolution or matrix multiplication with activations, normalizations, and
reductions. For each problem, Claude Code~\cite{anthropic2026claudecode} agents (Claude Opus~5.5) generated: one naive Triton reference kernel, compiled with Triton~3.7.0 to PTX for \texttt{sm\_80} and five Trainium NKI kernels implementing distinct strategies.
All 100 Triton references match a float64 PyTorch reference in the Triton interpreter, and all 500
NKI kernels pass differential testing on \texttt{trn2} hardware within $10^{-3}$ on three random
inputs. Comparing each NKI kernel against its problem's Triton reference gives 500 cases.

\heading{Results.}
Table~\ref{tab:eval:ai} summarizes the outcomes across all 500 cases. \sys reaches a verdict on 377
kernels (75.4\%): 357 (71.4\%) are proved \veq to their NVIDIA Triton reference and 20 (4.0\%) are
\vneq, while 65 (13.0\%) end in \vunknown and 58 (11.6\%) yield no verdict.

\begin{table}[t]
\centering
\footnotesize
\setlength{\tabcolsep}{4pt}
\begin{tabular}{@{}lrr@{}}
\toprule
Outcome & Cases & Share \\
\midrule
\veq & 357 & 71.4\% \\
\vneq & 20 & 4.0\% \\
\midrule
\vunknown (budget or uncertified) & 65 & 13.0\% \\
No verdict (executor refusals) & 58 & 11.6\% \\
\midrule
\textbf{Total} & \textbf{500} & \textbf{100.0\%} \\
\bottomrule
\end{tabular}
\caption{Outcomes on 500 AI-generated Trainium NKI kernels across all 100 KernelBench level-2
problems, each checked against an agent-generated Triton reference.}
\label{tab:eval:ai}
\end{table}

\heading{Disagreements.}
We inspected all 20 \vneq verdicts and found no bugs in the passing NKI kernels; every disagreement
is a constant-representation artifact with a gap of about $10^{-8}$. In 15 cases (three problems),
the Triton reference receives a slope (0.1, 0.01, or 0.2) as a float32 launch argument while the NKI
kernel embeds it as an exact rational literal ($1/10$, $1/100$, or $1/5$). In the remaining five
cases, the NKI kernel writes LeakyReLU using 0.8 or 0.99, which stay rounded in the expression
graph.

\subsection{Coverage and Limits Across Production Libraries}
\label{sec:eval:coverage}

\heading{Verdict coverage.}
Table~\ref{tab:eval:verdicts} shows the outcome across the 605 source kernels
(Table~\ref{tab:eval:corpus}). \sys reaches a verdict on 405 of 605 kernels (66.9\%): 290 are \veq
(including 41 subset-only verdicts under reviewed output maps), 103 are \vneq,
and 12 are kernel bugs. 

\begin{table*}[t]
\centering
\footnotesize
\setlength{\tabcolsep}{4pt}
\begin{tabular}{@{}lrrrrrrr@{}}
\toprule
Hardware pair & Kernels & Bug & \veq & \vneq & \vunknown & Refused & Verdict \\
\midrule
AMD$\leftrightarrow$NVIDIA & 480 & 7 & 209 & 87 & 38 & 139 & 303 (63.1\%) \\
NKI$\leftrightarrow$NVIDIA & 125 & 5 & 81 & 16 & 4 & 19 & 102 (81.6\%) \\
\midrule
\textbf{Total} & \textbf{605} & \textbf{12} & \textbf{290} & \textbf{103} & \textbf{42} & \textbf{158} & \textbf{405 (66.9\%)} \\
\bottomrule
\end{tabular}
\caption{Outcome per source kernel (one NVIDIA counterpart each).
Per case, 3,844 of 6,564 (58.6\%) reach a verdict.}
\label{tab:eval:verdicts}
\end{table*}

\heading{Why kernels reach no verdict.}
The 200 comparable kernels without a verdict all stop cleanly on a named refusal (158) or an \vunknown (42; 22 exhaust the execution budget).

Most refusals reflect a modeling boundary shared across real-valued symbolic kernel verifiers,
including Volta~\cite{dubey2025volta}, Racer~\cite{vu2026racer}, DIRIGO~\cite{biberstein2026dirigo},
and the real-valued functional layer of TensorLean~\cite{qiang2026tensorlean}. To scale equivalence
checking to thousands of outputs, these tools represent floating-point values as exact reals rather
than symbolic bitvectors, which cannot directly express arbitrary bit-level reinterpretation of
symbolic floats. %
In our corpus, 42 kernels stop on integer or bit-level operations on float data,
38 on non-finite or uninitialized seed values outside the exact model, and 28 on unmodeled
instructions; a few individual patterns block several kernels each.
Another 42 kernels hit a genuinely harder symbolic-execution limit: symbolic addresses from
data-dependent gathers or pointer arithmetic that loses buffer provenance. The remaining 8 stop on asynchronous copies, semaphores or collective
barriers. This also explains why coverage is substantially higher on Trainium than on AMD:
NKI's tile-level NISA IR exposes structured tensor accesses, whereas AITER's low-level HIP/LLVM IR
makes heavier use of float bit-tricks and raw pointer arithmetic.

Finally, 42 kernels reach neither a proof nor a seed witness (\vunknown). While easy comparisons
finish quickly---inequivalent pairs are refuted immediately at the seed $\sigma$, and structurally
identical expression trees are proved in milliseconds---proving large or mixed
polynomial--transcendental expressions requires decomposing each output into solver-sized subgoals.
In \S\ref{sec:eval:cost}, we show how the split checker rescues hard cases that defeat Z3 and SymPy
individually, and break down why the remaining \vunknown cases do not resolve.

\subsection{Verification Runtime and Cost Breakdown}
\label{sec:eval:cost}

\heading{End-to-end runtime.}
Verification is practical on one CPU server.
Across the 6,551 cases with campaign timing, the median case takes 10\,s of wall time, 81\% finish within a minute, and
93\% within ten minutes. Cases that reach \veq are fastest (median 4.3\,s, 91\% within a minute);
\vneq cases take longer (median 23.8\,s) because the witness must be certified.
\vunknown cases take longest (median 914\,s) because half of them run out of budget while executing
the programs (median 1,211\,s); the 160 that reach the prover take a median of 134\,s. The whole
corpus ran in about seven hours with 64 cases at a time.

\heading{Time breakdown by stage.}
For cases with a verdict, symbolic execution dominates across timed stages: 59\% is the NVIDIA side, 30\%
the AMD or Trainium side, 7\% compilation, and under 4\% the equivalence check itself (excluding 18.6\% serialization and process overhead).

\heading{Easy and hard comparisons.}
Most cases never reach a solver: of the 3,977 cases whose two sides finish executing, 2,583 are
\veq without a solver (2,543 structurally identical) and 715 are \vneq at the seed. On the
remaining 679 cases (omitting 55 that the campaign proved but the rerun's newer engine stops
before a solver, leaving 624), we rerun the comparison stage (120\,s budget, keeping the parallel
seed check and Racer's shape reduction~\cite{vu2026racer}) with four checkers: the split prover
(\S\ref{sec:backend:checker}) with 32 or 1 workers, and single-solver baselines sending each whole
output entry to Z3 or SymPy alone. Among the 464 proved \veq cases, we call a case \emph{easy} if a
single solver alone proves it within 10\,s (410 cases) and \emph{hard} if neither single solver can
prove it within 120\,s (54 cases; nothing lies in between). Hard cases are rare on AMD (2 of 267)
and common on Trainium (52 of 197), coming from five kernels with large output expressions. Given
whole entries, Z3 refuses 42 as too large and times out on 12, and SymPy times out on all 54; the
split prover decomposes each entry into small jobs and proves all 54 (and every case any single
solver proves). The other 160 cases remain \vunknown under all checkers, but 81 are not prover
failures (e.g., expressions that differ off the seed $\sigma$; Supplementary Material \S S4,
Figure~S2). Excluding those, the split prover proves 95.2\% of Trainium cases (197/207) and 79.5\%
of AMD cases (267/336).

\begin{figure}[t]
\centering
\includegraphics[width=\columnwidth]{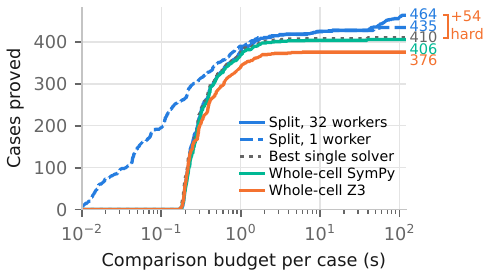}
\caption{Cases proved (of 464 \veq cases that need a proof) against the comparison budget per case.}
\label{fig:eval:cactus}
\end{figure}

\heading{How workers accelerate hard cases.}
Figure~\ref{fig:eval:cactus} shows cases proved versus comparison budget: within 120\,s, the split
prover proves 464 cases with 32 workers and 435 with one, versus 410 for the best single solver
(SymPy 406, Z3 376). Workers are decisive on large outputs: 29 large-output cases (27 hard and two easy; up to 98,560
output entries) exhaust the 120\,s budget during the seed check with one worker, but finish in
51--107\,s with 32. Varying workers from 1 to 32 across the 29 large-output cases that one worker
cannot prove within 120\,s, eight workers already prove all 29 and 16 achieve the lowest median time, showing that 8--16 workers
suffice in practice. 

\section{Related Work}
\label{sec:relwork}

\heading{Symbolic equivalence checking for GPU kernels.}
Volta~\cite{dubey2025volta} proves extensional equivalence over reals for
``structured-CTA'' CUDA kernels with statically known control flow, addresses,
and matching CTA grids.
Racer~\cite{vu2026racer} scales PTX-level \method in SymPy~\cite{sympy} using
shape reduction, a lockstep CTA scheduler, and idiom templates with exact
numeric refutation.
DIRIGO~\cite{biberstein2026dirigo} checks mixed PyTorch/CUDA programs under the
Output-Space Hypothesis by tracing GPU execution, lowering PTX to symbolic
expressions, and discharging per-location queries in Z3~\cite{demoura2008z3}
under data-independent control flow.
Unlike these single-vendor NVIDIA tools, \sys compares kernels across
incompatible post-lowering IRs by isolating hardware execution in per-chip executors that meet at values
in \shared.
\sys also handles data-dependent branches, gathers, and routing concolically
with certified intervals, owns a hash-consed
canonical DAG that refutes bugs upfront at $\sigma$, and splits remaining
entries across both Z3 and SymPy.

\heading{Formal verification and property checking for GPU kernels.}
A complementary line of work formally verifies GPU kernels against explicit
specifications or proves concurrency and memory-safety properties.
TensorLean~\cite{qiang2026tensorlean} formally verifies production NVIDIA PTX
kernels against user-written tensor specifications with PTX semantics
mechanized in Lean~4~\cite{demoura2021lean4}, proving data-race freedom, termination, real functional correctness,
and floating-point round-off bounds.
SentryWard~\cite{wu2026sentryward} verifies warp-specialized Blackwell PTX
kernels for fixed shapes and launch configurations, deriving a
schedule-independent happens-before graph to prove well-synchronization,
data-race freedom, resource lifetimes, and equivalence to a PyTorch reference
over reals.
ProofWright~\cite{chatterjee2025proofwright} explores agentic formal
verification of LLM-generated CUDA kernels, while
GPUVerify~\cite{betts2012gpuverify}, Faial~\cite{cogumbreiro2021faial}, and
GKLEE~\cite{li2014gklee} check concurrency and memory-safety properties (races,
barrier divergence, deadlocks).
These tools are complementary to \sys: whereas \sys focuses on reference-based equivalence checking across heterogeneous
vendor IRs with data-dependent branching, their verification techniques can aid
\sys in extending support to data-race freedom and floating-point bounds across
hardware.

\heading{Equivalence checking for tensor graphs and compilers.}
Equivalence checking has also been applied above the kernel level to tensor
programs and compilers.
TensorRight~\cite{arora2025tensorright} verifies high-level tensor graph
rewrite rules for arbitrary ranks and sizes, and
TrainVerify~\cite{lu2025trainverify} verifies that distributed LLM training
plans match single-device specifications.
Alive2~\cite{lopes2021alive2} performs bounded SMT-based translation validation
for LLVM IR, but validates transformations within a single CPU IR rather than
reconciling incompatible accelerator IRs and mixed polynomial--transcendental
real expressions.

\heading{Testing and fuzzing for DL systems and GPU kernels.}
In practice, cross-backend and kernel correctness still relies heavily on
dynamic differential testing and fuzzing.
CRADLE~\cite{pham2019cradle} cross-checks DL framework backends,
NNSmith~\cite{liu2023nnsmith} fuzzes DL compilers with generated computation
graphs, and cuFuzz~\cite{ibnziad2026cufuzz} combines host/device coverage with
sanitizers to fuzz CUDA programs.
While effective for crashes and sanitizer errors, dynamic testing samples
inputs sparsely and requires loose cross-hardware tolerances that mask
small-magnitude logic bugs.
\section{Discussion and Conclusion}
\label{sec:discussion}

\heading{Limitations and future work.}
\sys trades completeness for tractability along three boundaries.
First, \veq proves exact-real equivalence on one concolic path and fixed schedule, leaving race freedom, schedule independence, and IEEE rounding (\texttt{fp16} overflow) unchecked; pairing \sys with race detectors~\cite{betts2012gpuverify,cogumbreiro2021faial}, multi-seed exploration, and static round-off bounds~\cite{qiang2026tensorlean} can close these gaps.
Second, executors refuse bit-level float reinterpretation, provenance-losing gathers, and async or multi-device collectives; because each chip has its own executor, adding support for more IR idioms or new chips (TPUs, MTIA, Maia) does not require changing \shared or the prover.
Third, comparing against a reference misses shared bugs and requires checking if \vneq is an intentional library difference; still, using \sys in AI kernel-generation loops can replace loose tolerances with concrete counterexamples.

\heading{Conclusion.}
We present \sys, a cross-hardware symbolic equivalence checker for AI kernels: per-chip concolic executors for PTX, AMDGPU LLVM IR, and Trainium NISA MLIR meet in \shared, while seed refutation and a parallel Z3/SymPy split prover reach verdicts on 66.9\% of 605 AITER and NKI-library kernels (13 bugs) and prove 71.4\% of 500 AI-generated Trainium kernels equivalent.

\bibliographystyle{plain}
\bibliography{references}

\end{document}